\pdfoutput=1
\documentclass[11pt,a4paper]{article}

\usepackage[T1]{fontenc}
\usepackage{lmodern}
\usepackage[margin=1in]{geometry}
\usepackage{amsmath,amssymb,amsthm}
\usepackage{booktabs}
\usepackage{authblk}
\usepackage[colorlinks,allcolors=blue]{hyperref}
\usepackage[natbibapa]{apacite}
\AtBeginDocument{\urlstyle{same}}

\newcommand{\doi}[1]{\href{https://doi.org/#1}{\nolinkurl{https://doi.org/#1}}}

\theoremstyle{plain}
\newtheorem{assumption}{Assumption}

\newtheorem{lemma}{Lemma}
\newtheorem{proposition}{Proposition}
\newtheorem{corollary}{Corollary}
\theoremstyle{remark}
\newtheorem{remark}{Remark}

\newcommand{\E}{\mathbb{E}}
\newcommand{\1}{\mathbf{1}}
\newcommand{\Phibar}{\bar\Phi}
\newcommand{\AS}{\mathrm{AS}}
\newcommand{\LVR}{\mathrm{LVR}}
\newcommand{\F}{\mathcal F}


\hypersetup{bookmarksdepth=2}

\title{Loss-Versus-Rebalancing for Proprietary AMMs: A Local-Time Comparison with Constant-Function Market Makers}

\author[1]{Santiago Di Paolo}
\author[1]{Agust\'in Mu\~noz Gonz\'alez}
\author[1,2]{Juan Pablo Pinasco\thanks{Corresponding author: \texttt{jpinasco@dm.uba.ar}}}

\affil[1]{Pol Labs SAS, Juan D. Jackson 1018, Montevideo, Uruguay}
\affil[2]{(On leave) Departamento de Matem\'atica, Facultad de Ciencias Exactas y Naturales, and Instituto de Investigaciones Matem\'aticas ``Luis A. Santal\'o'' (IMAS) UBA-CONICET, Universidad de Buenos Aires, Pab.~1, Ciudad Universitaria, Av.~Cantilo s/n, CABA, C1428, Argentina}

\date{}

\begin{document}

\maketitle

\begin{abstract}
Unlike constant-function market makers (CFMMs), which quote a fixed curve, proprietary automated market makers (PropAMMs) are on-chain pools repriced by one maker around its fair-value estimate. We study the loss-versus-rebalancing (LVR) of a curve, or of a replenished quote, as half the price's local time integrated against the depth measure. We prove the identity for atomic depth measures and show that, for a Brownian price and a compactly supported holding density, a fixed quote ladder that is never re-centred converges to the curve's LVR as its spacing vanishes. Re-centring at every update turns a PropAMM's LVR into a charge per window rather than a rate. When the quote is centred at fair value, the information lag is $L$ and one informed taker trades at the end of the window, the expected charge net of the half-spread $h$ is the Bachelier strangle $2\sigma\sqrt{L}\,\psi(h/\sigma\sqrt{L})$. Shorter blocks leave a CFMM's LVR of $\sigma^2/8$ unchanged and only shift it between fees and arbitrage profit, whereas a shorter information lag lowers the PropAMM's charge. On Ethereum, builder-side ordering supplies the timing condition among a set of sufficient conditions for zero gross LVR: it applies when maker and taker have equal latency and each submits as soon as it receives its information.
\end{abstract}



\section{Introduction}\label{sec:intro}

A constant-function market maker (CFMM) posts liquidity along a fixed curve. Its price moves only when someone trades against it, so after every move of the external price the pool is stale until an arbitrageur realigns it. \citet{MilionisMoallemiRoughgardenZhang2022LVR} (hereafter MMRZ) measure the resulting cost as loss-versus-rebalancing (LVR), the gap between the pool and a portfolio that holds the same quantities but trades at the external price. For the constant-product pool this cost accrues at the rate $\sigma^2/8$ per unit of pool value and unit of time.

A proprietary automated market maker (PropAMM) is an on-chain pool whose executable price is set by a single market maker, who rewrites it between trades with inexpensive update transactions. On Solana, PropAMMs carried more than half of SOL/USDC volume by 2026, and they also operate on Base and Monad \citep{SolmazHeimbachMilionis2026}. The maker quotes a price near its own estimate of fair value and moves the quote as that estimate moves. This raises two questions: what is the LVR of such a pool, and how does it compare with that of a CFMM?

MMRZ's rate formula, $\ell=\tfrac12\sigma^2P^2|x^{*\prime}(P)|$, cannot be applied literally to a quote. The holdings of a fixed-size quote are a step function of price, so $x'=0$ almost everywhere and $x'$ is undefined at the strikes. MMRZ note this for a limit order (their Example~6) and indicate in a footnote that a local-time construction exists. \citet[Section~3.2.1, eq.~(15)]{RiskTungWang2026} write the LVR of a CFMM with liquidity profile $L(q)$ as half the local time of the price integrated against the profile, and in their Example~3.1 they take $L(q)=l\,\delta(q-q_0)$, liquidity at a single price, to obtain half the local time at $q_0$. We adopt this representation, state and prove it as a measure-theoretic result that covers atoms, and apply it to makers who re-center their quotes frequently.

\subsection{Contributions and organization of the paper.} Since PropAMMs appeared very recently, there are few theoretical results devoted to them. Moreover, the specific financial differences with CFMMs were not analyzed yet. This work is a first step in this direction.

\begin{enumerate} 
\item \emph{PropAMMs in Solana and Ethereum}. We review in Section~\ref{sec:mech} the main differences between CFMMs and PropAMMs. Also, we briefly describe the Solana and Ethereum environments, and how PropAMMs operate in each one.
\item \emph{The representation with atoms, and the static-ladder limit} (Proposition~\ref{prop:dist}). Following \citet[eq.~(15)]{RiskTungWang2026}, we state the representation for any non-increasing right-continuous holding function and any continuous semimartingale price whose finite-variation part is absolutely continuous with respect to its quadratic variation. The proof handles atoms directly instead of substituting $\delta$-functions. Part~(d) shows that, for a Brownian price and a compactly supported holding density, a dense ladder that is never re-centred converges to the MMRZ value. This limit does not cover the constant-product curve, whose support is not compact.
\item \emph{Re-centering turns LVR into a charge per window.} In the representation $\LVR=\tfrac12\int\Lambda^k\,\mu(dk)$, a CFMM's depth measure is fixed, so local time accrues continuously and LVR is a rate. A PropAMM re-centres its atoms at every update, so local time accrues only while each quote is live, starting from distance $h$, and LVR becomes a charge per window (Sections~\ref{sec:prop} and~\ref{sec:short}). For a quote exposed to lag $L$, the expected charge equals the value of a stale quote, which is both a Bachelier strangle and the free option of \citet{CopelandGalai1983}: $2\sigma\sqrt L\,\psi(h/\sigma\sqrt L)$ (Proposition~\ref{prop:quote}). The formula follows by using  \citet[eq.~(17)]{RiskTungWang2026}, the expected LVR of a fixed profile under a martingale price, applied to the two-atom profile of one quote during its window. Our contribution is to treat each window as a separate application of that result, with the lag as the window length. We have not found an earlier application to on-chain makers that update their quotes.
\item \emph{Block-time decomposition} (Section~\ref{sec:short}). For a CFMM, a shorter block changes only how a fixed $\sigma^2/8$ is split between fees and arbitrage, which we call compensation. For a PropAMM, a shorter lag reduces the charge itself, which we call reduction: the charge falls as $\sqrt L$ at $h=0$ and faster than any power of $L$ for fixed $h>0$.

\item \emph{A sufficient condition for zero gross LVR under builder-side ordering} (Proposition~\ref{prop:builder}). Gross LVR is zero if the taker's side and the execution event are measurable with respect to the maker's information at its last update and the price is a martingale in a filtration containing the taker's information. The proof is an application of optional sampling. The timing rule that some Ethereum builders implement delivers the first part when latencies are equal.
\item \emph{A per-volume normalisation} (Proposition~\ref{prop:vol}). Per unit of informed volume, both mechanisms, CFMM and PropAMM, pay an amount of order $\sigma\sqrt{\text{time}}$, but they depend differently on the half-spread or fee.
\end{enumerate}

\paragraph{Related literature.} The closed form for the expected payoff of a call on an arithmetic Brownian motion goes back to \citet{Bachelier1900}. \citet{CopelandGalai1983} treat a dealer's quotes as options written to informed traders, and \citet{GlostenMilgrom1985} derive the spread from a zero-profit condition in a Bayesian sequential-trade model. The other classical source of the spread, inventory risk, for a limit-order book with arithmetic Brownian mid-price,  is treated by \citet{AvellanedaStoikov2008}, who abstract from asymmetric information; we do the opposite and set inventory costs to zero (Assumption~\ref{A:val} below). \citet{CarrJarrow1990} use the stop-loss start-gain decomposition, which is the single-strike local-time identity, for option valuation. \citet{BudishCramtonShim2015} study the sniping of stale quotes in limit order books. Costly monitoring with the risk of being picked off is analysed by \citet{FoucaultRoellSandas2003}, latency as a state variable of market making by \citet{MenkveldZoican2017} and \citet{AitSahaliaSaglam2024}, and last look by \citet{Oomen2017LastLook} and \citet{CarteaJaimungalWalton2019LastLook}.

On the AMM side, MMRZ define LVR for CFMMs with a twice-differentiable value function; their Example~6 notes that a limit order is not covered, and a footnote points to local time. \citet{MilionisMoallemiRoughgarden2025Fees} and \citet{NezlobinTassy2025} add fees and block times for CFMMs, and \citet[Theorem~2 and Remark~3]{FukasawaMaireWunsch2025} use Tanaka's formula to obtain LVR for concentrated liquidity. \citet{RiskTungWang2026} write LVR for a general liquidity profile as half the local time integrated against the profile. For a profile concentrated at one price this is half the local time at that price (their Example~3.1), and for a martingale price the expected LVR of a fixed profile is the value of a strip of European options weighted by depth (their eq.~(17)). \citet{SolmazHeimbachMilionis2026} measure PropAMMs on Solana, Base and Monad; we are not aware of an earlier measurement. Related designs that return arbitrage value to liquidity providers include \citet{McMenaminDazaMazorra2023Diamond} and \citet{AdamsMoallemiReynoldsRobinson2026amAMM}. \citet{AminiFeinstein2026OPAMM} study oracle-driven CFMMs and separate the effect of lag from that of oracle error in LVR. \citet{MilionisMoallemiRoughgarden2023Complexity} explain why on-chain venues used curves rather than quotes, and equilibrium AMM liquidity is studied by \citet{LeharParlour2025Uniswap} and \citet{CapponiJia2021Adoption}. The ordering of PropAMM transactions on Ethereum L1 is described in public forum posts \citep{NeuderBahrani2026PropAMMsEthereum,NeuderBahrani2026TodayTomorrow}.

In the papers we found, the local-time results concern a liquidity profile that is fixed in price, and the option-based results concern a quote with no blockchain execution. None of them treats a quote that is re-centred at every update, the window or lag over which such a quote is exposed, how block length acts on the resulting charge as opposed to a CFMM's rate, or the information conditions under builder-side ordering, although our search may have missed relevant work. The expected charge of one window can be found in \citet[eq.~(17)]{RiskTungWang2026} applied to a two-atom profile and evaluated by Bachelier's formula, and our part is its closed form in the lag and its application to makers that update their quotes. This paper supplies these four missing elements, together with the statement for atomic depth measures and the static-ladder limit.

Let us remark that the zero-profit spread used in Section~\ref{sec:spread} is the static condition of \citet{GlostenMilgrom1985} and \citet{CopelandGalai1983} with Gaussian innovations, adapted from the stale-quote sniping setting of \citet{BudishCramtonShim2015}.

The paper is organized as follows. In Section~\ref{sec:mech} we fix the notation and assumptions, and we describe how PropAMMs operate on Solana, Ethereum L1 and Base. Section~\ref{sec:cfmm} recalls the LVR of curve AMMs, with fees and discrete blocks. In Section~\ref{sec:prop} we obtain the LVR of a quote through local time, decompose the maker's P\&L, and order the regimes by the information lag. Section~\ref{sec:comp} is devoted to the comparison between both mechanisms: per informed arrival, per unit of informed volume, under short block times, and through the competitive spread. In Section~\ref{sec:break} we discuss where the results break, and we close the paper with some conclusions and open problems in Section~\ref{sec:concl}. The proofs of Lemma~\ref{lem:psi} and Corollary~\ref{cor:unif} are in Appendix~\ref{app:proofs}, and the derivation for CFMMs with fees and discrete blocks is in Appendix~\ref{app:cpmm}.

\section{Two mechanisms and their execution environments}\label{sec:mech}

\subsection{Notations, definitions and assumptions}

\paragraph{Notation.} $X_t$ denotes the log fair value of the risky asset, in basis points (bps) of a reference level, with time $t$ measured in seconds. $W$ is a standard Brownian motion and $(\F_t)$ its augmented filtration. We write $\varphi$ and $\Phi$ for the standard normal density and distribution function, $\Phibar=1-\Phi$, and
\begin{equation}\label{eq:psi}
\psi(z)=\varphi(z)-z\Phibar(z),\qquad z\in\mathbb R.
\end{equation}
For a continuous semimartingale $Y$, $\Lambda^k_t(Y)$ denotes its local time at level $k$ accumulated over $[s,t]$ (defined in Section~\ref{sec:lt}); we write $\Lambda^k_t$ when $Y$ is clear.

\paragraph{CFMM.} A CFMM holds reserves on a curve. Under continuous arbitrage, its holding of the risky asset is a deterministic, non-increasing function $x(P)$ of the external price $P$, and its value $V(P)$ satisfies $V'=x$ (MMRZ, Lemma~1). Its executable price moves only through trades.

\paragraph{PropAMM.} At an update time $s$, a PropAMM maker posts an ask at $X_s+h$ and a bid at $X_s-h$, $h\ge0$, by sending an update transaction to its own pool contract. The quote remains executable until the next update or until it is taken. In practice the quote is a ladder of sizes and prices around an anchor \citep{SolmazHeimbachMilionis2026}; we analyse one unit per side and treat ladders in Proposition~\ref{prop:dist}(c).

\paragraph{Information lag.} The lag $L$ of a take is the information time of the taker minus the information time of the executable price that the taker meets. A positive lag, $L>0$, means that the taker knows more recent prices than those embedded in the quote. For a CFMM between arbitrages, $L$ is the time since the last arbitrage; for a PropAMM, it is the age of the quote at the time of the take plus any difference in latency between maker and taker.

\paragraph{Assumptions.} The following hold throughout unless a statement says otherwise.
\begin{assumption}[Fair value]\label{A:bm}
$X_t=X_0+\sigma W_t$, the log fair price in bps, with $\sigma>0$ constant (bps$/\sqrt{\mathrm s}$). 
\end{assumption}
\begin{assumption}[Valuation]\label{A:val}
Cash flows are valued at fair value by their expectation under the law of $W$ (risk neutrality). A position bought at log price $p$ is worth $X_t-p$ bps of notional at $t$. This linearises $e^{X_t-p}-1$; the relative error is $O(|X_t-p|)$, below $5\times10^{-4}$ for $|X_t-p|\le5$\,bps.
\end{assumption}
\begin{assumption}[Quote]\label{A:quote}
At information time $s$ the maker posts one unit at $K_+=X_s+h$ (ask) and one unit at $K_-=X_s-h$ (bid), $h\ge0$, with zero initial inventory. The quote is executable until $u=s+L$, $L>0$.
\end{assumption}
\begin{assumption}[Exact fair value]\label{A:exact}
The maker centres its quote at the fair value $X_s$ itself, with no estimation error. (Remark~\ref{rem:eta} relaxes this.)
\end{assumption}
\begin{assumption}[Informed taker]\label{A:inf}
A taker who knows $X_u$ arrives at $u$ and trades one unit only if it gains: it buys if $X_u>K_+$ and sells if $X_u<K_-$.
\end{assumption}
\begin{assumption}[Costs]\label{A:cost}
No protocol fee, gas or hedging cost, unless introduced explicitly.
\end{assumption}
\noindent\emph{Remark on Assumption~\ref{A:bm}.} Under geometric Brownian motion, $\log P$ has drift $\alpha-\sigma^2/2$. With $\sigma=62.95\%$ per year and $|\alpha|\le1$ per year, $|\alpha-\sigma^2/2|\le1.198$ per year, so over 12\,s the drift moves the log price by less than $5\times10^{-3}$\,bps, compared with a diffusive scale of $\sigma\sqrt{12\,\mathrm s}\approx3.9$\,bps. Working with the log price in bps also removes the factor $P^2$ that appears in MMRZ's geometric formulas.

\subsection{Solana: short slots and fee-priority ordering}\label{sec:solana}

Let us briefly describe the Solana ecosystem of PropAMM. This was the first chain that implemented them, and the main reasons were the short slot length and the low gas costs.

Solana produces blocks by leader rotation. A leader schedule maps validator keys to slots, where a slot is ``the period of time for which each leader ingests transactions and produces a block'', and ``a leader produces at most one block per slot'' \citep{SolanaTerminology}. The protocol has no separate market for block building: the leader itself orders the transactions of its slot.

The protocol's target slot time was 400\,ms until August 2026. Under SIMD-0525 the target was lowered in four steps of 50\,ms, to 350\,ms from 21 August 2026 (epoch 1020), 300\,ms from 28 August (epoch 1024), 250\,ms from 18 September (epoch 1037) and 200\,ms from 9 October 2026 (epoch 1053), with the block skip rate serving as the criterion for proceeding to each step \citep{SolanaReducedSlotTimes}.  

 According to the public description of current practice, the slot ``is divided into 50ms batches that are auctioned off through Jito'', and ``within each batch, transactions are generally ordered by the fee paid per compute unit'' \citep{NeuderBahrani2026TodayTomorrow}. Because that post still refers to a 400\,ms slot, we cite it for the batch structure only. Fees consist of a base fee of 5{,}000 lamports per signature and an optional prioritization fee equal to the compute-unit price times the compute-unit limit, and ``the prioritization fee increases the likelihood that the current leader schedules your transaction ahead of competing ones'' \citep{SolanaFeesDocs}.

At the median, a PropAMM update uses about 600 compute units, compared with about  7{,}000 for a swap, and makers bid 304{,}000-2{,}200{,}000 micro-lamports per compute unit on updates, compared with 5{,}600-22{,}000 on trades \citep[Section~7.1]{SolmazHeimbachMilionis2026}. Because an update consumes few compute units, a high price per compute unit buys an early position within a batch at a low total cost.

Let us analyze the consequences for the lag. Suppose the maker updates in every batch and its update is ordered before the takes of the same batch. An informed take then meets a quote whose information time precedes its own by at most about one batch plus any latency difference. Under this update policy we therefore expect $L$ to be bounded by the batch length (50\,ms) or, if the maker updates once per slot, by the slot length. The slot length is 213\,ms according to the last-hour performance samples and $216$-$217$\,ms according to \texttt{getBlockTime} in October 2026, and about 400\,ms in the sample of \citet{SolmazHeimbachMilionis2026}. Speed reduces $L$, but no rule makes it negative: ``there is no explicit guarantee about maker inclusion and priority on Solana'' \citep{NeuderBahrani2026TodayTomorrow}, and a taker who bids more per compute unit can be ordered before the update. Since the maker pays for every update, whether or not it is traded against, its update cost is a cost per unit of time. Proposition~\ref{prop:quote} applies with $L>0$ of the order of $0.05$-$0.4$\,s (Table~\ref{tab:as}), or $0.05$-$0.2$\,s with the new slot times.

\subsection{Ethereum L1: ordering instead of speed}\label{sec:eth}

 We now turn to Ethereum, where a naive PropAMM that posts updates as ordinary transactions faces two problems: blocks are long relative to price moves, and each update costs gas and can be ordered after a take that exploits the stale quote. We then describe how builder-side ordering addresses them.

Ethereum divides time into 12\,s slots \citep{EthereumPoSDocs}, and, under proposer-builder separation, blocks are assembled by specialized builders, and the proposer of each slot selects one of them through an auction \citep{HeimbachKifferTorresWattenhofer2023PBS}. Every transaction pays the EIP-1559 base fee.

\begin{table}[t]\centering\small
\begin{tabular}{lrrrrrrrr}\toprule
 & \small L(s) & \small a & \small AS(L,0) &AS(L,0.25) & AS(L,0.5) & AS(L,1) &   $P(h{=}0.5)$\\\midrule
ETH & 0.05 & 0.251 & 0.200 & 0.042 & 0.004 & 0.000 &  0.046\\
ETH & 0.213 & 0.517 & 0.413 & 0.210 & 0.092 & 0.010 &  0.334\\
ETH & 0.4 & 0.709 & 0.566 & 0.350 & 0.201 & 0.051 &  0.481\\
ETH & 2 & 1.585 & 1.265 & 1.031 & 0.827 & 0.509 &  0.752\\
ETH & 12 & 3.883 & 3.098 & 2.855 & 2.624 & 2.200 &  0.898\\
\midrule
SOL & 0.05 & 0.287 & 0.229 & 0.061 & 0.009 & 0.000 &  0.081\\
SOL & 0.213 & 0.592 & 0.473 & 0.264 & 0.132 & 0.022  & 0.399\\
SOL & 0.4 & 0.812 & 0.648 & 0.428 & 0.267 & 0.085 &  0.538\\
SOL & 2 & 1.815 & 1.448 & 1.212 & 1.003 & 0.663 & 0.783\\
SOL & 12 & 4.446 & 3.547 & 3.303 & 3.070 & 2.637 &  0.910\\
 
\bottomrule\end{tabular}
\caption{Expected LVR of a two-sided unit quote per informed arrival, $\AS(L,h)$, in bps of notional, with $h$ in bps and $a=\sigma\sqrt L$. The lags correspond to the following: $L=0.05$\,s, the Solana batch and the freshness margin $b$ in the public builder-side description; $0.213$\,s, the measured Solana slot in October 2026, close to a Base flashblock (0.2\,s); $0.4$\,s, the Solana slot target until August 2026 and the regime of the sample of \citet{SolmazHeimbachMilionis2026}; $2$\,s, a Base block; $12$\,s, an Ethereum slot.}\label{tab:as}
\end{table}

The authors in \citet{NeuderBahrani2026PropAMMsEthereum} identify three problems with a PropAMM whose updates go through the public mempool. First, the price is stale within the slot: ``12\,s of stale prices are much worse than 1.6\,s''. Second, each update pays gas: ``each transaction has to pay the 1559 base fee''. Third, the builder controls ordering and inclusion, so it can omit the maker's update and take the arbitrage against the stale quote itself: ``naïvely launching a PropAMM contract on Ethereum would result in the censor and arbitrage strategy at the builder level''. In the notation of this paper, the first and third problems mean that $L>0$ is of the order of a slot, so that $\AS(12\,\mathrm s,h)$ applies (Table~\ref{tab:as}), and the second adds a cost per update.

The solution comes from a direct integration with block builders. Some of them  offer an interface governed by the following rules \citep{NeuderBahrani2026PropAMMsEthereum,NeuderBahrani2026TodayTomorrow}:
\begin{enumerate}
\item makers send signed updates directly to the builder rather than to the public mempool;
\item ``the latest maker update for the corresponding PropAMM is inserted immediately before the first take (maker priority)'';
\item updates ``only land onchain if there is a corresponding take'', so a quote that nobody trades against costs no gas;
\item a freshness rule with margin $b$ (the freshness margin used throughout the paper): ``the trade is only valid if it is at least 50ms older than the latest update from the maker''. The margin is configurable, and 50\,ms is ``the canonical example''. The post describes the purpose of the rule as follows: ``Maker freshness provides a structural latency advantage to market makers (a last look) to ensure they have time to update before any take lands on their PropAMM.''
\end{enumerate}

Takers typically reach these venues through routers. One public router contract re-quotes every PropAMM and the Uniswap~v3 pool at execution time, within the same transaction, executes against the best PropAMM, and falls back to Uniswap~v3 if no PropAMM meets the order's minimum output \citep{LambdaClass2026Router2}. Because the choice is made at inclusion rather than at submission, a maker that worsens its quote just before the block is built loses the trade to the other venues, which the developers describe as protection against quote spoofing. The minimum-output check, made against the balance the recipient actually receives, bounds the taker's loss if all quotes worsen.

Updates are written to a shared on-chain registry, which the draft ERC-8324 standardises \citep{ERC8324}. In its reference implementation, a write is accepted if and only if
\[\begin{aligned}&\texttt{block.timestamp}-\texttt{MAX\_UPDATE\_AGE}\ \le\ \texttt{updateTimestamp}\\&\qquad\le\ \texttt{block.timestamp}+\texttt{MAX\_UPDATE\_LEAD\_TIME},\end{aligned}\]
with both constants in seconds.  An update must therefore carry the timestamp of the block in which it lands, so it is valid only in its own slot.

This arrangement is a promise by participating builders, not a protocol guarantee, and it holds only in blocks that a participating builder constructs. Moreover, a builder that holds several valid updates from the same maker within a slot can insert an older one instead of the latest. The validity rule permits this because all of these updates carry the slot's timestamp.  

Let us consider now the consequence for the lag. Let $u$ be the taker's information time and $t_q$ the information time of the update inserted before its take. The freshness rule constrains the times at which the builder receives transactions, not information times. If, for both maker and taker, submission time equals information time and the latency to the builder is the same, the rule gives $t_q-u\ge b$, so $L=u-t_q\le-b<0$. Under these conditions the rule implies condition (B1) of Proposition~\ref{prop:builder}. The interface does not, however, deliver condition (B2), that the inclusion decision uses no prices after $t_q$, which depends on the builder's conduct. Nor does it deliver the martingale hypothesis of that proposition, whose economic reading, (B3), is that the taker has no information outside the maker's filtration. If the builder inserts a stale update, the take returns to $L>0$, with $L$ as large as the age of the inserted update within the slot. Since an update is paid for only when it is traded against, the update cost is a cost per fill rather than per unit of time.

Let us compare this with Solana, which reduces $L$ through speed (short slots, 50\,ms batches) and inexpensive, fee-prioritised updates, and keeps $L$ positive but small. Ethereum L1 keeps 12\,s slots and makes $L$ negative through ordering, at the cost of having to trust the builder. In practice, $L$ is still positive although close to zero, due to latency and delays.

Finally, let us briefly mention Layer 2. On Base, each 2\,s block consists of ten 200\,ms ``flashblocks'', within which transactions are ordered by fee \citep{BaseFlashblocksSpec,AnchuriFeltenMamageishvili2026Flashblocks}. As on Solana, the maker competes for early position with inexpensive updates \citep{SolmazHeimbachMilionis2026}, so $L>0$, of the same order of a flashblock or a block. 


\section{LVR for curve AMMs}\label{sec:cfmm}

This section derives MMRZ's rate in the form used later. Let the external price process $Y$ be a continuous semimartingale with values in an open interval $I$, and let the pool hold $x(Y_t)$ units of the risky asset, with value $V(Y_t)$ and $V'=x$ on $I$.

\paragraph{Step 1 (rebalancing portfolio).} The self-financing portfolio that holds $x(Y_r)$ units at each $r\in[s,t]$, starting from value $V(Y_s)$, is worth
\begin{equation}\label{eq:R}
R_t=V(Y_s)+\int_s^t x(Y_r)\,dY_r .
\end{equation}
\paragraph{Step 2 (pool value, \texorpdfstring{$C^2$}{C2} case).} If $V\in C^2(I)$, It\^o's formula gives
\[
V(Y_t)=V(Y_s)+\int_s^tV'(Y_r)\,dY_r+\tfrac12\int_s^tV''(Y_r)\,d\langle Y\rangle_r .
\]
\paragraph{Step 3 (difference).} With $V'=x$ and $V''=x'\le0$,
\begin{equation}\label{eq:mmrz}
\LVR_t:=R_t-V(Y_t)=\tfrac12\int_s^t|x'(Y_r)|\,d\langle Y\rangle_r .
\end{equation}
With $Y=P$ geometric, $d\langle P\rangle_r=\sigma^2P_r^2\,dr$ and \eqref{eq:mmrz} is MMRZ's rate in Lemma~2:
$$\ell=\tfrac12\sigma^2P^2|x'(P)|.$$

\paragraph{Step 4 (constant product).} For $x(P)=\sqrt{\Gamma/P}$, $V(P)=2\sqrt{\Gamma P}$, with $\Gamma>0$ the constant-product constant: $|x'(P)|=\tfrac12\sqrt\Gamma\,P^{-3/2}$, so $\ell=\tfrac12\sigma^2P^2\cdot\tfrac12\sqrt\Gamma\,P^{-3/2}=\tfrac14\sigma^2\sqrt{\Gamma P}=\tfrac{\sigma^2}{8}V$. This is MMRZ's $\sigma^2/8$ per unit of value and time (their Example~3). 

\subsection{Fees and discrete blocks} With a fee $\gamma$ on the input and $g=-\log(1-\gamma)$, the pool trades only when the log mispricing $\chi=\log(P/p)$ leaves $[-g,g]$, and arbitrage then pushes it back to the edge of this interval. To first order in $g$, the total LVR is still $\sigma^2/8$ per unit of value and time, and the block length $\Delta$ determines how it is split between fees paid to the pool and arbitrage profit. \citet{MilionisMoallemiRoughgarden2025Fees} derive the split for Poisson block times. For fixed block times, \citet[Corollary~3.1]{NezlobinTassy2025} give the per-block arbitrage profit $\ell\sigma_b^2/(2+\sqrt{2\pi}\,\gamma_{\rm NT}/(|\zeta(1/2)|\sigma_b))$, where $\ell$ is the liquidity per unit of log price, $\sigma_b=\sigma\sqrt\Delta$ and $\gamma_{\rm NT}$ is the pool's spread. Interpreting $\gamma_{\rm NT}$ as the full width $2g$ of the no-trade band, which is our reading of their notation, and using $\ell=V/4$ for the constant-product pool, the arbitrageur's share of the LVR is
\begin{equation}\label{eq:split}
\frac{\text{arbitrage}}{\LVR}=\frac{\kappa}{1+\kappa},\qquad \kappa=\frac{\beta\sigma\sqrt\Delta}{g},\qquad \beta=-\frac{\zeta(1/2)}{\sqrt{2\pi}}\approx0.5826,
\end{equation}
and the fee share is $1/(1+\kappa)$, for $\xi=\sigma\sqrt\Delta/g\ll1$ and to first order in $g$. Appendix~\ref{app:cpmm} gives a self-contained derivation based on the identity $\mathrm{QV}=\sum_i(2gd_i+d_i^2)+O(g^2)+\text{martingale}$, where $d_i$ is the overshoot of arbitrage $i$ beyond the band, together with a numerical check of $\E[d^2]/(2\E[d])=\beta\sigma\sqrt\Delta$. The constant $\beta$ is the standard first-order correction for discretely monitored barriers \citep{BroadieGlassermanKou1997,AsmussenGlynnPitman1995}.

\section{LVR for PropAMMs}\label{sec:prop}

For the sake of clarity, let us stress the main steps in the derivation of the LVR formula for PropAMMs. We first explain why the previous formula does not hold in this setting. Then, we extend It\^o's formula to holdings that jump at the strikes and obtain the LVR of any depth profile as integrated local time (Proposition~\ref{prop:dist}), and we compute the expected LVR of a quote. We decompose the maker's profit and loss (P\&L) into inventory risk, spread net of adverse selection, and update and hedging costs, and show that only the second term carries the expected LVR charge (Proposition~\ref{prop:pnl}).

\subsection{Why the rate formula does not apply}
\paragraph{Step 5 (holdings and value of a quote).} Under Assumption~\ref{A:quote}, suppose that an arbitrageur executes the quote every time $X$ crosses a strike and that the quote is replenished at the same strike afterwards. We call this the reversible version, because it reproduces what a curve does. The maker's holding and value as functions of the price are
\begin{equation}\label{eq:xquote}
x(X)=\1\{X<K_-\}-\1\{X\ge K_+\},\qquad V(X)=c_0-(X-K_+)^+-(K_--X)^+ ,
\end{equation}
where $c_0$ is a constant. The holding $x$ is right-continuous and non-increasing, $x'=0$ off $\{K_-,K_+\}$, and $V''=-\delta_{K_+}-\delta_{K_-}$ in the sense of distributions. Since $V\notin C^2$, Step~2 fails, and \eqref{eq:mmrz} gives zero even though the maker loses whenever the price crosses a strike.

\subsection{Local time}\label{sec:lt}
\paragraph{Step 6 (local time).} For a continuous semimartingale $Y$, the local time $\Lambda^k_t$ at level $k$ over $[s,t]$ is the continuous non-decreasing process in the Tanaka formula
\begin{equation}\label{eq:tanaka}
(Y_t-k)^+=(Y_s-k)^++\int_s^t\1\{Y_r>k\}\,dY_r+\tfrac12\Lambda^k_t ,
\end{equation}
and it satisfies the occupation-times formula $\int_s^tf(Y_r)\,d\langle Y\rangle_r=\int_{\mathbb R}f(k)\Lambda^k_t\,dk$ for every non-negative Borel $f$ \citep[Ch.~VI, \S1]{RevuzYor1999}. Moreover, $\Lambda^k_t=0$ for $k$ outside the range $\{Y_r:r\in[s,t]\}$, which is a compact interval. We use the version of $\Lambda^k$ that is right-continuous in $k$.

\paragraph{Step 7 (It\^o-Tanaka-Meyer).} If $V$ is a difference of convex functions with left derivative $V'_-$ and second distributional derivative $V''(dk)$ (a signed Radon measure), then
\begin{equation}\label{eq:itm}
V(Y_t)=V(Y_s)+\int_s^tV'_-(Y_r)\,dY_r+\tfrac12\int_{\mathbb R}\Lambda^k_t\,V''(dk)
\end{equation}
\citep[Ch.~VI, \S1]{RevuzYor1999}.

\begin{proposition}[Distributional LVR]\label{prop:dist}
Let $Y=Y_s+M+A$ be a continuous semimartingale with values in an open interval $I$, with local martingale part $M$ and finite-variation part $A$, such that $dA$ is absolutely continuous with respect to $d\langle Y\rangle$ (this holds for Brownian motion, $A=0$, and for geometric Brownian motion). Let $x:I\to\mathbb R$ be non-increasing and right-continuous (hence locally bounded on $I$), let $\mu=-dx\ge0$ be its depth measure on $I$, and let $V$ satisfy $V(y)-V(y_0)=\int_{y_0}^yx(r)\,dr$. With $R$ as in \eqref{eq:R},
\begin{equation}\label{eq:dist}
\LVR_t=R_t-V(Y_t)=\tfrac12\int_I\Lambda^k_t\,\mu(dk)\ \ge0 .
\end{equation}
\begin{enumerate}
\item[(a)] If $\mu(dk)=|x'(k)|\,dk$, then $\LVR_t=\tfrac12\int_s^t|x'(Y_r)|\,d\langle Y\rangle_r$, which is \eqref{eq:mmrz} (MMRZ). The constant-product pool, $x(P)=\sqrt{\Gamma/P}$ on $I=(0,\infty)$, is of this type.
\item[(b)] For the quote \eqref{eq:xquote}, $\mu=\delta_{K_-}+\delta_{K_+}$ and $\LVR_t=\tfrac12(\Lambda^{K_+}_t+\Lambda^{K_-}_t)$.
\item[(c)] For a ladder of sizes $q_j\ge0$ at strikes $K_j$, $\LVR_t=\tfrac12\sum_jq_j\Lambda^{K_j}_t$.
\item[(d)] Let $Y=X$ (Assumption~\ref{A:bm}) and let $x$ be $C^1$ with $|x'|$ continuous. For a ladder that is posted once and never re-centred (each level is replenished after every crossing), with strikes on a grid of mesh $\delta$ and sizes $q_j=|x'(K_j)|\delta$, the ladder LVR in (c) converges to the MMRZ value in (a) as $\delta\to0$, for $x'$ supported in a compact set: almost surely for each fixed $t$, and uniformly in $t$ on compact intervals.
\end{enumerate}
\end{proposition}
\begin{proof}
$V$ is concave with right derivative $V'_+=x$ (since $x$ is right-continuous) and left derivative $V'_-(y)=x(y^-)$, and $V''= -\mu$ in the sense of distributions. The It\^o-Tanaka-Meyer formula is stated for functions on $\mathbb R$. On the open interval $I$ we therefore apply it up to the exit time of $Y$ from a compact subinterval $[c,d]\subset I$, on which $V$ coincides with a difference of convex functions on $\mathbb R$, and then let $[c,d]$ increase to $I$; since $Y$ has continuous paths in $I$, the exit times tend to infinity. Subtracting \eqref{eq:itm} from \eqref{eq:R} gives
\[
R_t-V(Y_t)=\int_s^t\bigl(x(Y_r)-V'_-(Y_r)\bigr)\,dY_r-\tfrac12\int\Lambda^k_t\,V''(dk).
\]

Let $f=x-V'_-$. This function is locally bounded and non-zero only on the set $N$ of atoms of $\mu$, which is countable and hence Lebesgue-null. By the occupation-times formula, the local-martingale part $\int_s^tf(Y_r)\,dM_r$ has quadratic variation $\int_s^tf(Y_r)^2\,d\langle Y\rangle_r=\int f(k)^2\Lambda^k_t\,dk=0$, so it is zero almost surely. The same formula with $f=\1_N$ gives $\int_s^t\1_N(Y_r)\,d\langle Y\rangle_r=0$. Hence the set of times at which $Y$ sits at an atom has $d\langle Y\rangle$-measure zero, and therefore $dA$-measure zero by absolute continuity, so the finite-variation part $\int_s^tf(Y_r)\,dA_r$ vanishes as well. 

The second term is $\tfrac12\int\Lambda^k_t\,\mu(dk)$. It is finite for two reasons: $\Lambda^k_t=0$ outside the range of $Y$ on $[s,t]$, a compact subset of $I$ on which $\mu$ is finite because $x$ is locally bounded; and $k\mapsto\Lambda^k_t$, being right-continuous with left limits, is bounded on that compact range. The version of $\Lambda$ that is right-continuous in $k$ is jointly measurable in $(k,\omega)$ \citep[Ch.~VI, \S1]{RevuzYor1999}, so the integrals in $k$ are well defined. This matters for the constant-product pool, whose $\mu$ is infinite near $P=0$. Non-negativity follows from $\Lambda^k\ge0$. 

Part (a) is the occupation-times formula with $f=|x'|$, and parts (b) and (c) follow by substituting $\mu$. When the strikes are $\F_s$-measurable, as in (b), we apply the statement to $Y_r=X_{s+r}-X_s$, which is independent of $\F_s$, with fixed strikes $\pm h$. For (d), recall that $(k,t)\mapsto\Lambda^k_t$ is almost surely jointly continuous for Brownian motion \citep[Ch.~VI, \S1]{RevuzYor1999}. For fixed $t$, $\sum_j|x'(K_j)|\Lambda^{K_j}_t\delta$ is a Riemann sum of a continuous, compactly supported integrand and converges to $\int|x'(k)|\Lambda^k_t\,dk$. On a compact time interval the integrand is uniformly continuous in $(k,t)$, so the convergence is uniform in $t$.
\end{proof}

\noindent Proposition~\ref{prop:dist} expresses the two mechanisms in a single formula: both pay the local time of the price at the levels where they hold depth. The CFMM's depth is spread over the whole price range and does not move, so the charge accrues continuously. The PropAMM's depth consists of two atoms that the maker moves to $X_{s'}\pm h$ at every update $s'$, so each quote accumulates local time only while it is live, starting at distance $h$ from each strike. Part~(d) identifies a case in which the two coincide, for a Brownian price and a compactly supported holding density: a dense ladder that is never re-centred.

\subsection{Expected LVR of a quote}

The expected loss of a stale quote to an informed taker is a known quantity. It is the value of the option that the quote writes \citep{CopelandGalai1983}, and under an arithmetic Brownian price it is a Bachelier call on each side \citep{Bachelier1900}. It also follows directly from \citet[eq.~(17)]{RiskTungWang2026}: for a martingale price and a fixed profile with second antiderivative $\Psi$, the expected LVR is $\E[\Psi(P_T)]-\Psi(P_0)$, and during one window the quote's profile is $\delta_{K_-}+\delta_{K_+}$, with $\Psi(y)=(y-K_+)^++(K_--y)^+$ and $\Psi(X_s)=0$. We restate the result in the LVR framework, derive it both through local time (Steps~8-9) and directly (Step~10), and use it for the comparison.

\begin{lemma}[Gaussian call]\label{lem:psi}
Let $D\sim N(0,a^2)$, where $a>0$, and $h\in\mathbb R$. Then,
$$\E[(D-h)^+]=a\,\psi(h/a).$$
Moreover, 
\begin{itemize}
    \item[(i)] $\psi'=-\Phibar$, $\psi''=\varphi$; \item[(ii)] $\psi(0)=\varphi(0)=1/\sqrt{2\pi}$; \item[(iii)] $\psi(z)=\varphi(z)z^{-2}(1+O(z^{-2}))$ as $z\to\infty$; \item[(iv)] $\int_z^\infty\Phibar(y)\,dy=\psi(z)$; \item[(v)] $\frac{d}{da}[a\psi(h/a)]=\varphi(h/a)$.
\end{itemize}\end{lemma}
\noindent The proof is in Appendix~\ref{app:proofs}.

\paragraph{Step 8 (expected local time).} Let $Y=X$. Conditional on $\F_s$, $X_r-X_s\sim N(0,\sigma^2(r-s))$, with density $p_{r-s}$. We take $f=\1_{(k-w,k+w)}/(2w)$ in the occupation-times formula and take conditional expectations. Fubini's theorem applies because the integrands are non-negative and, by the choice of version in the proof of Proposition~\ref{prop:dist}, jointly measurable in $(y,\omega)$, so that
\[
\frac1{2w}\int_{k-w}^{k+w}\E[\Lambda^y_u\mid\F_s]\,dy=\sigma^2\int_0^L\frac{P(|X_{s+r}-k|<w\mid\F_s)}{2w}\,dr .
\]
Now let $w\to0$. On the left, the map $y\mapsto\E[\Lambda^y_u\mid\F_s]=2\E[(X_u-y)^+\mid\F_s]-2(X_s-y)^+$ (by Tanaka's formula, since the stochastic integral has zero mean) is continuous, so the average converges to $\E[\Lambda^k_u\mid\F_s]$. On the right, the integrand converges to $p_r(k-X_s)$ and is bounded by $\sup_yp_r(y)=(2\pi\sigma^2r)^{-1/2}$, which is integrable on $(0,L]$, so dominated convergence gives
\begin{equation}\label{eq:elt}
\E[\Lambda^k_u\mid\F_s]=\sigma^2\int_0^Lp_r(k-X_s)\,dr,\qquad \sigma^2p_r(h)=\frac{\sigma}{\sqrt r}\,\varphi\!\Bigl(\frac{h}{\sigma\sqrt r}\Bigr).
\end{equation}
\paragraph{Step 9 (closed form).} Let $a(L)=\sigma\sqrt L$ and $F(L)=a\,\psi(h/a)$, $h>0$. With $z=h/a$, $dz/dL=-z/(2L)$, and Lemma~\ref{lem:psi}(i),
\[
F'(L)=\frac{\sigma}{2\sqrt L}\psi(z)+\sigma\sqrt L\,\bigl(-\Phibar(z)\bigr)\Bigl(-\frac{z}{2L}\Bigr)=\frac{\sigma}{2\sqrt L}\bigl[\psi(z)+z\Phibar(z)\bigr]=\frac{\sigma}{2\sqrt L}\varphi(z).
\]
As $L\downarrow0$, $z\to\infty$ and $F(L)\le a\varphi(z)/z^2\to0$, because the Mills bound $\Phibar(z)\ge\varphi(z)z/(1+z^2)$ for $z>0$ gives $\psi(z)\le\varphi(z)/(1+z^2)\le\varphi(z)/z^2$. Hence $\int_0^L\frac{\sigma}{\sqrt r}\varphi(\frac{h}{\sigma\sqrt r})\,dr=2F(L)$, and by \eqref{eq:elt} with $k=K_\pm$, $|k-X_s|=h$,
\begin{equation}\label{eq:halfLT}
\tfrac12\E[\Lambda^{K_\pm}_u\mid\F_s]=a\,\psi(h/a).
\end{equation}
For $h=0$ the same identity holds by continuity, with $\psi(0)=\varphi(0)$.

\paragraph{Step 10 (direct check, no reversibility).} Apply \eqref{eq:tanaka} at $k=K_+$ with $(X_s-K_+)^+=0$. The stochastic integral has a bounded integrand and zero conditional mean, so $\tfrac12\E[\Lambda^{K_+}_u\mid\F_s]=\E[(X_u-K_+)^+\mid\F_s]$. With $D=X_u-X_s\sim N(0,a^2)$, Lemma~\ref{lem:psi} gives $\E(D-h)^+=a\psi(h/a)$, in agreement with Step~9. The identity holds in expectation but not path by path: 
$$\tfrac12\Lambda^{K_+}_u=(X_u-K_+)^+-\int_s^u\1\{X_r>K_+\}\,dX_r,$$ and the two sides of the expectation identity have different variances. Under Assumptions~\ref{A:val} and~\ref{A:inf}, a one-shot quote executed once at $u$ loses $\E[(X_u-K_+)^++(K_--X_u)^+]$ in expectation, and Step~10 shows that this equals the expected local-time LVR of the reversible quote. The expected value therefore does not depend on whether the quote is replenished, and it can be obtained without local time, as a Bachelier strangle with strikes $\pm h$ on the move $D$. The local-time derivation is a representation that places this value alongside MMRZ's; the losses of the one-shot and the reversible quote agree in expectation, not path by path.

\begin{proposition}[Expected LVR of a two-sided quote]\label{prop:quote}
Under Assumptions~\ref{A:bm}-\ref{A:cost}, with $a=\sigma\sqrt L$ and $z=h/a$,
\begin{equation}\label{eq:AS}
\AS(L,h):=\E[\LVR_u\mid\F_s]=\E\bigl[(X_u-K_+)^++(K_--X_u)^+\bigm|\F_s\bigr]=2\sigma\sqrt L\,\psi\!\Bigl(\frac{h}{\sigma\sqrt L}\Bigr).
\end{equation}
$\AS$ is the maker's expected loss to the informed taker, net of the half-spread it earns on informed fills; by convention, $\AS>0$ denotes a loss. Moreover:
\begin{enumerate}
\item[(i)] $h=0$: $\AS=2a\varphi(0)=\sigma\sqrt{2L/\pi}$.
\item[(ii)] $\partial_L\AS=\sigma\varphi(z)/\sqrt L>0$, $\partial_h\AS=-2\Phibar(z)<0$, $\partial_\sigma\AS=2\sqrt L\,\varphi(z)>0$.
\item[(iii)] $L\downarrow0$ with $h>0$ fixed: $\AS=2a^3h^{-2}\varphi(h/a)(1+O(L))$, which tends to zero faster than any power of $L$.
\item[(iv)] Under Assumption~\ref{A:inf} the probability that the informed taker trades is $2\Phibar(z)$. In the reversible version with continuous monitoring, the probability that a given strike is crossed during the window is $2\Phibar(z)$ by the reflection principle.
\end{enumerate}
\end{proposition}
\begin{proof}
The first equality is Proposition~\ref{prop:dist}(b) with \eqref{eq:halfLT}; the second is Step~10. (i)-(iii): Lemma~\ref{lem:psi}(ii), (v), (i), (iii) with $\partial_La=\sigma/(2\sqrt L)$, $\partial_\sigma a=\sqrt L$. (iv): $P(D>h)+P(D<-h)=2\Phibar(z)$; $P(\max_{r\le L}(X_{s+r}-X_s)\ge h)=2\Phibar(z)$.
\end{proof}

\begin{remark}[The half-spread acts as a fee]\label{rem:fee}
In MMRZ with fees, the arbitrageur collects the LVR less the fees \citep{MilionisMoallemiRoughgarden2025Fees}. In \eqref{eq:AS} the half-spread enters through the strike, so $\AS(L,h)$ is already the LVR net of the half-spread collected from informed takers. Adding $\sigma^2/8$, or any other CFMM rate, to $\AS$ would count the same loss twice, since $\sigma^2/8$ is the rate associated with the constant-product depth density, which is not the PropAMM's depth measure.
\end{remark}

\begin{remark}[Estimation error]\label{rem:eta}
Replace Assumption~\ref{A:exact} by a quote centred at $X_s+\eta$, with $\eta\sim N(0,\tau^2)$ independent of $W$. The informed taker buys if and only if $D-\eta>h$ and then gains $D-\eta-h$. Since $D-\eta\sim N(0,\sigma^2L+\tau^2)$ as a sum of independent Gaussians, Lemma~\ref{lem:psi} and symmetry give the exact expression
\[
\AS_\tau(L,h)=2\sqrt{\sigma^2L+\tau^2}\;\psi\Bigl(\frac{h}{\sqrt{\sigma^2L+\tau^2}}\Bigr).
\]
As $L\to0$ the charge tends to $2\tau\psi(h/\tau)>0$, so estimation error places a lower bound on what a shorter lag can achieve. Because the expectation here is taken over both $W$ and $\eta$, $\AS_\tau$ is not the quantity $\E[\LVR_u\mid\F_s]$ of Proposition~\ref{prop:dist} for a quote centred at $X_s$; it is the expected loss of the one-shot quote.
\end{remark}

\begin{remark}[Volatility uncertainty]\label{rem:convex}
$G(a)=a\psi(h/a)$ has $G'(a)=\varphi(h/a)$ (Lemma~\ref{lem:psi}(v)) and $G''(a)=\varphi(h/a)\,h^2/a^3\ge0$. If $a$ is random, for example the square root of a stochastic integrated variance over the window, Jensen's inequality gives $\E[2G(a)]\ge2G(\E a)$, so a constant-$\sigma$ calibration with $a_{\rm cal}=\E a$ understates the expected charge. The sign of the bias is not general, however. A calibration from mean realised variance sets $a_{\rm cal}=\sqrt{\E a^2}\ge\E a$, and $G$ is increasing. At $h=0$, $G$ is linear and $\E G(a)=G(\E a)\le G(a_{\rm cal})$, so the constant-$\sigma$ value overstates the charge. For $h>0$ the sign depends on $h/a$ and on the law of $a$.
\end{remark}

\begin{corollary}[Uniform arrival in the window]\label{cor:unif}
If the informed taker arrives at a time uniform on $(s,s+L]$ instead of at $u=s+L$, independent of $W$, the expected loss is
\begin{equation}\label{eq:unif}
\bar\AS(L,h)=\frac1L\int_0^L\AS(t,h)\,dt=\tfrac23\sigma\sqrt L\,M(z),\qquad M(z)=(2+z^2)\varphi(z)-z(3+z^2)\Phibar(z),
\end{equation}
with $z=h/(\sigma\sqrt L)$. At $h=0$, $\bar\AS=\tfrac23\AS(L,0)$.
\end{corollary}
\noindent The proof is in Appendix~\ref{app:proofs}.

\subsection{P\&L decomposition}
\begin{proposition}[Maker P\&L]\label{prop:pnl}
Let the maker's fills occur at times $t_i\in[0,T]$ with sign $\epsilon_i=+1$ if the maker sells and $-1$ if it buys, at log prices $p_i$, and let $q_t$ be its inventory (piecewise constant, right-continuous, $q_0=0$). Marking to $X_T$, the trading P\&L is
\begin{equation}\label{eq:pnl}
\Pi_T=\underbrace{\int_0^Tq_{t-}\,dX_t}_{\text{market risk}}+\underbrace{\sum_i\epsilon_i\,(p_i-X_{t_i})}_{\text{spread minus adverse selection}}-\text{update costs}-\text{hedging costs}.
\end{equation}
Under Assumption~\ref{A:bm}, if $q$ is predictable with $\E\int_0^Tq_t^2dt<\infty$, the first term has mean zero and variance $\sigma^2\E\int_0^Tq_t^2\,dt$.
\end{proposition}
\begin{proof}
Each fill changes cash by $\epsilon_ip_i$ and inventory by $-\epsilon_i$, so marking to $X_T$ gives $\Pi_T=\sum_i\epsilon_ip_i+q_TX_T$. Summation by parts with $q$ piecewise constant gives $q_TX_T=\int_0^Tq_{t-}dX_t+\sum_iX_{t_i}(q_{t_i}-q_{t_i-})=\int_0^Tq_{t-}dX_t-\sum_i\epsilon_iX_{t_i}$. The mean and variance follow from the martingale property and the It\^o isometry.
\end{proof}
\noindent This is the analogue of MMRZ's Theorem~1 and Corollary~1. Under Assumption~\ref{A:val}, holding inventory is costless in expectation. It becomes costly only under risk aversion or when hedging is costly, and that cost then appears as a separate term rather than as part of LVR. For informed fills under Assumptions~\ref{A:quote}-\ref{A:inf}, the expectation of the middle term is $-\AS(L,h)$ per informed arrival.

\subsection{Regimes ordered by the information lag}\label{sec:regimes}

\begin{proposition}[No LVR when the maker's information is newer]\label{prop:builder}
Let $(\mathcal G_t)\supseteq(\F_t)$ be a filtration containing all information used by the maker, the taker and the block builder, and assume $X$ is a $(\mathcal G_t)$-martingale. Let $t_q$ be a bounded $(\mathcal G_t)$-stopping time, the information time of the maker's last update, and let the take execute at $K=X_{t_q}+\epsilon h$, with $\epsilon=+1$ if the maker sells and $-1$ if it buys. Assume:
\begin{enumerate}
\item[(B1)] the taker's side $\epsilon$ is measurable with respect to $\mathcal G_{t_q}$ (a limit price, or minimum output, matters only through the execution event in (B2));
\item[(B2)] the execution event $E$ is $\mathcal G_{t_q}$-measurable: the builder includes or excludes the take without using prices after $t_q$.
\end{enumerate}
Then for every bounded $(\mathcal G_t)$-stopping time $T$ with $T\ge t_q$ almost surely (in particular every deterministic $T\ge\sup t_q$),
\begin{equation}\label{eq:builder}
\E\bigl[\epsilon(K-X_T)\1_E\bigm|\mathcal G_{t_q}\bigr]=h\,\1_E .
\end{equation}
The maker earns $h$ per fill in expectation, so its gross LVR is zero, and in the sign convention of \eqref{eq:AS} the regime yields $-h\,P(E)$ per take. An informed taker as in Assumption~\ref{A:inf} expects $-h$ per fill and abstains when $h>0$.
\end{proposition}
\begin{proof}
On $E$, $\epsilon(K-X_T)=\epsilon(K-X_{t_q})-\epsilon(X_T-X_{t_q})=h-\epsilon(X_T-X_{t_q})$, since $\epsilon(K-X_{t_q})=\epsilon^2h=h$. By (B1)-(B2), $\epsilon\1_E$ is $\mathcal G_{t_q}$-measurable and bounded, and by optional sampling for the martingale $X$ and the bounded stopping time $T\ge t_q$, $\E[X_T-X_{t_q}\mid\mathcal G_{t_q}]=0$. This gives \eqref{eq:builder}.
\end{proof}

\begin{remark}[\emph{Economic reading of the filtration.}] The hypothesis that $X$ is a martingale in a filtration containing the taker's information is the formal version of a third condition, (B3): the taker has no information beyond the maker's that predicts $X_T-X_{t_q}$, such as knowledge of its own order flow. If (B3) fails, $X$ is not a $(\mathcal G_t)$-martingale for the filtration that generates the taker's decision, and the proposition does not apply. 
\end{remark} 

\begin{remark}[\emph{Mapping to the builder-side rule.}] Section~\ref{sec:eth} shows that, if submission time equals information time and latencies to the builder are equal, the freshness rule gives $L=u-t_q\le-b<0$, which implies (B1). The rule does not deliver (B2), which fails if the builder conditions inclusion on prices after $t_q$, nor (B3), which fails if the taker holds information that the maker's filtration lacks, such as order flow. In either case adverse selection reappears.

A builder that inserts an older but still valid update instead of the latest one returns the take to $L>0$, with $L$ as large as the age of that update within the slot, and $\AS(L,h)$ then applies; the bound on $L$ comes from the fact that the deployed registry accepts an update only in the block whose timestamp it carries (Section~\ref{sec:eth}). Finally, if the maker's latency exceeds the taker's by more than $b$, the lag is again positive, $L>0$.
\end{remark} 

Table~\ref{tab:regimes} orders the mechanisms by the information lag of an informed take and gives the expected LVR in each regime.

\begin{table}[t]\centering\small
\begin{tabular}{p{0.27\textwidth}p{0.22\textwidth}p{0.40\textwidth}}\toprule
Mechanism & Lag of an informed take & Expected LVR\\\midrule
CFMM (constant product) & since last arbitrage & $\sigma^2/8$ per unit value per unit time; split \eqref{eq:split} between fees and arbitrage\\
PropAMM, $L>0$ (Solana, L2, public mempool) & quote age $+$ latency gap & $\AS(L,h)=2\sigma\sqrt L\,\psi(h/\sigma\sqrt L)$ per informed arrival \\
PropAMM, builder-side ordering, (B1), (B2), martingale hypothesis & $L\le-b<0$ & $0$ gross; $-h\,P(E)$ net per take\\
PropAMM, stale update inserted & up to validity window & $\AS(L,h)=2\sigma\sqrt L\,\psi(h/\sigma\sqrt L)$\\\bottomrule
\end{tabular}
\caption{The mechanisms ordered by the information lag of an informed take.}\label{tab:regimes}
\end{table}

\section{Comparison}\label{sec:comp}

\subsection{Scaling}
The CFMM's LVR is a rate, $\sigma^2/8$ per unit of value and per unit of time, whereas the PropAMM's is a charge per informed arrival. The latter satisfies $\AS(L,h)\propto\sigma\sqrt L$ when $h=0$ or $h\propto\sqrt L$, and it falls faster than any power of $L$ for fixed $h>0$. The closed form assumes a single informed arrival at the end of the window. If the arrival time is uniform over the window (Corollary~\ref{cor:unif}), the charge is lower by the factor $\bar\AS/\AS$, which is $2/3$ at $h=0$. 

Arbitrageurs who monitor continuously and act at the first crossing fall under neither case. Because the two quantities have different units, comparing them requires either a rate of informed arrivals or a common denominator, and Proposition~\ref{prop:vol} uses informed volume as that denominator.

\begin{proposition}\label{prop:vol} The LVR per unit of informed volume
depends on the type of automated market maker:
\begin{itemize}
\item[(a)] PropAMM: under Assumptions~\ref{A:bm}-\ref{A:cost}, the informed taker's expected profit per unit traded, which is the maker's loss net of $h$ per unit of informed volume, is
\begin{equation}\label{eq:volprop}
m(L,h)=\E[D-h\mid D>h]=\frac{a\,\psi(z)}{\Phibar(z)},\qquad a=\sigma\sqrt L,\ z=h/a,
\end{equation}
with $m(L,0)=2\varphi(0)a\approx0.798\,a$ and $m(L,h)=a^2/h\,(1+O(z^{-2}))$ as $z\to\infty$.
\item[(b)] Consider a constant-product CFMM with fixed blocks of length $\Delta$, Gaussian log returns per block with standard deviation $s=\sigma\sqrt\Delta$, fee $g$, and arbitrage to the band edge in each block. To first order in $g$ and in the overshoot $d$, the arbitrageur's profit per unit of arbitrage volume (valued at the external price) is $\E[d^2]/(2\E[d])$. It equals $s\sqrt{\pi/8}\approx0.627\,s$ for $g=0$ and $\beta s\approx0.583\,s$ for $\xi=s/g\ll1$.
\end{itemize}
\end{proposition}
\begin{proof}
(a) By Assumption~\ref{A:inf} the taker buys one unit if and only if $D>h$ and then gains $D-h$, so we divide $\E(D-h)^+=a\psi(z)$ by $P(D>h)=\Phibar(z)$; sells are symmetric. At $z=0$, $\psi(0)/\Phibar(0)=2\varphi(0)$. The limit $z\to\infty$ follows from Lemma~\ref{lem:psi}(iii) and $\Phibar(z)=\varphi(z)z^{-1}(1+O(z^{-2}))$. (b) See Appendix~\ref{app:cpmm}, Steps C1-C4.
\end{proof}

\noindent Per unit of informed volume, both mechanisms pay an amount of order $\sigma\sqrt{\text{time}}$; they differ in how the half-spread enters. After an arbitrage, the CFMM sits at the edge of its no-trade band, so the next block's move is measured from that edge. The ratio $\E[d^2]/(2\E[d])$ depends on $g$ only through $\xi=s/g$: it is $0.627\,s$ at $g=0$ and $0.583\,s$ for $\xi\ll1$, so over that range it varies by less than 8\%. After an update, by contrast, the PropAMM's quote is centred at fair value, so the price must first move by $h$, and the profit per unit of informed volume falls as $a^2/h$ once $h\gg a$. The CFMM's depth also grows with the mispricing (liquidity $V/4$ per unit of log price), so its arbitrage volume per block is proportional to $s$, whereas the PropAMM's informed volume is at most the quoted size. Table~\ref{tab:vol} reports numbers at equal block length and lag. The equality $\Delta=L$ is only a normalisation for the table: on a given chain, a PropAMM's lag can be shorter than the block length that governs CFMM arbitrage.

\begin{table}[t]\centering\small
\setlength{\tabcolsep}{5pt}\begin{tabular}{lrrrrrrrr}\toprule
& & & \multicolumn{2}{c}{CFMM} & \multicolumn{4}{c}{PropAMM, $m(L,h)$}\\
\cmidrule(lr){4-5}\cmidrule(lr){6-9}
& $\Delta=L$ (s) & $\sigma\sqrt\Delta$ & $g=0$ & $\xi\ll1$ & $h=0$ & $h=0.5$ & $h=1$ & $h=2$\\\midrule
ETH & 0.213 & 0.517 & 0.324 & 0.301 & 0.413 & 0.275 & 0.197 & 0.120\\
ETH & 0.4 & 0.709 & 0.444 & 0.413 & 0.566 & 0.418 & 0.321 & 0.210\\
ETH & 2 & 1.585 & 0.993 & 0.924 & 1.265 & 1.099 & 0.963 & 0.756\\
ETH & 12 & 3.883 & 2.433 & 2.262 & 3.098 & 2.923 & 2.762 & 2.474\\
\midrule
SOL & 0.213 & 0.592 & 0.371 & 0.345 & 0.473 & 0.330 & 0.244 & 0.153\\
SOL & 0.4 & 0.812 & 0.509 & 0.473 & 0.648 & 0.496 & 0.391 & 0.265\\
SOL & 2 & 1.815 & 1.137 & 1.057 & 1.448 & 1.281 & 1.139 & 0.917\\
SOL & 12 & 4.446 & 2.786 & 2.590 & 3.547 & 3.371 & 3.207 & 2.911\\
 
\bottomrule\end{tabular}
\caption{Profit per unit of informed volume, in bps. CFMM: the arbitrageur's profit net of fee per unit of arbitrage volume, from Proposition~\ref{prop:vol}(b) to first order in $g$; this is not the LP's LVR per unit of volume. PropAMM: the informed taker's profit net of $h$, which equals the maker's loss net of $h$, from equation~\eqref{eq:volprop}, with $h$ in bps. The value $0.213$\,s is the measured Solana slot in October 2026, and $0.4$\,s the Solana slot target until August 2026. Volatilities are 62.95\% per year for ETH and 72.07\% for SOL.}\label{tab:vol}
\end{table}

\subsection{Short block times: compensation versus reduction}\label{sec:short}

Short block times act differently on the two mechanisms: on a CFMM they redistribute a fixed loss, and on a PropAMM they reduce it.

\paragraph{CFMM: compensation.} To first order in $g$, the total LVR of the constant-product pool is $\sigma^2/8$ per unit of value and time for every block length $\Delta$. The block length changes only the split \eqref{eq:split}: the arbitrageur's share is $\kappa/(1+\kappa)$ with $\kappa=\beta\sigma\sqrt\Delta/g$, and the remainder is paid to the pool as fees. Table~\ref{tab:split} reports the shares. For SOL at the measured current slot time, $\Delta=0.213$\,s, the arbitrageur keeps $25.7\%$, $6.5\%$ and $1.1\%$ of the LVR at fees of 1, 5 and 30\,bps. At $\Delta=0.4$\,s the shares are $32.1\%$, $8.6\%$ and $1.5\%$, and at $\Delta=12$\,s they are $34.1\%$ and $7.9\%$ at 5 and 30\,bps. At 1\,bp and $\Delta\ge2$\,s, $\xi>1$, so the first-order split is outside its range of validity; Table~\ref{tab:split} marks those cells. Shorter blocks thus compensate the liquidity provider through fees, but they do not reduce the LVR.

\paragraph{PropAMM: reduction.} The PropAMM's charge per window is $\AS(L,h)=2a\psi(h/a)$, with $a=\sigma\sqrt L$. It is linear in $\sigma$, and it is a charge per window or per informed arrival rather than a rate. As $L\to0$ it tends to zero, as $\sqrt L$ for $h=0$ and faster than any power of $L$ for $h>0$ (Proposition~\ref{prop:quote}(iii)). Short lags therefore reduce the charge itself, not its split. If an informed taker arrives in every window of length $L$, the implied loss rate $\AS(L,h)/L$ diverges as $L^{-1/2}$ for $h=0$ and tends to zero for $h>0$; in neither case does it approach $\sigma^2/8$ times a depth.

\paragraph{One expression for both.} In $\tfrac12\int\Lambda^k\mu(dk)$, the CFMM's $\mu$ is fixed and absolutely continuous, so local time accrues continuously at every level. The PropAMM re-centres its atoms at $X\pm h$ at each update, and each update starts the accumulation again from distance $h$. For a Brownian price and a compactly supported holding density, the two coincide when the maker posts a dense ladder and never re-centres it (Proposition~\ref{prop:dist}(d)).

\paragraph{Consequence for measurement.} Applying $\sigma^2/8$ to a PropAMM conflates a rate per unit of value with a charge per informed arrival, and the conversion would require an arrival rate that the formula does not supply. On a common denominator, the gap between the two mechanisms depends on $L$ and $h$. For SOL with $h=0.6$\,bps, the expected loss per informed arrival is $0.217$\,bps at $L=0.4$\,s, $0.096$\,bps at $L=0.213$\,s and $0.004$\,bps at $L=0.05$\,s; per unit of informed volume, it is $0.472$, $0.310$ and $0.104$\,bps. On a CFMM, the arbitrageur's profit net of fee per unit of arbitrage volume is $0.47$-$0.51$\,bps with $0.4$\,s blocks and $0.35$-$0.37$\,bps with $0.213$\,s blocks (Table~\ref{tab:vol}). With the lag equal to the block length, the ratio of CFMM to PropAMM per unit of volume is $1.00$-$1.08$ at $0.4$\,s and $1.12$-$1.20$ at $0.213$\,s. Comparing a PropAMM with $L=0.05$\,s against a CFMM with $0.4$\,s blocks gives a ratio of $4.5$-$4.9$, and against $0.213$\,s blocks a ratio of $3.3$-$3.6$. Per informed arrival, the PropAMM values at $L=0.4$ and $0.05$\,s differ by a factor of about 57.

\begin{table}[t]\centering\small
\begin{tabular}{lrrrrr}\toprule
& $\Delta$ (s) & $\sigma\sqrt\Delta$ (bps) & fee 1\,bp & fee 5\,bps & fee 30\,bps\\\midrule
ETH & 0.213 & 0.517 & 23.2 & 5.7 & 1.0\\
ETH & 0.4 & 0.709 & 29.2 & 7.6 & 1.4\\
ETH & 2 & 1.585 & 48.0$^\dagger$ & 15.6 & 3.0\\
ETH & 12 & 3.883 & 69.3$^\dagger$ & 31.1 & 7.0\\
SOL & 0.213 & 0.592 & 25.7 & 6.5 & 1.1\\
SOL & 0.4 & 0.812 & 32.1 & 8.6 & 1.5\\
SOL & 2 & 1.815 & 51.4$^\dagger$ & 17.5 & 3.4\\
SOL & 12 & 4.446 & 72.1$^\dagger$ & 34.1 & 7.9\\
 
\bottomrule\end{tabular}
\caption{Arbitrageur's share of the CFMM's LVR, $\kappa/(1+\kappa)$ in \%, with $\kappa=\beta\sigma\sqrt\Delta/g$ and $g=-\log(1-\text{fee})$. $^\dagger$: $\xi=\sigma\sqrt\Delta/g>1$, outside the regime $\xi\ll1$ of \eqref{eq:split}.   $\Delta=0.213$\,s is the measured Solana slot in October 2026. The total LVR, $\sigma^2/8$, does not depend on $\Delta$.}\label{tab:split}
\end{table}

\subsection{Competitive spread}\label{sec:spread}
Let informed takers arrive at rate $\lambda_I$ and uninformed takers at rate $\lambda_U$, each trading one unit, with the uninformed buying or selling with probability $1/2$ independently of $X$, and let updates arrive at rate $\nu$ and cost $c$ each. Under Assumptions~\ref{A:bm}-\ref{A:inf} with a fixed lag $L>0$, the maker's expected profit rate is $\lambda_Uh-\lambda_I\AS(L,h)-c\nu$. This rate is strictly increasing in $h$, with derivative $\lambda_U+2\lambda_I\Phibar(z)$, and negative at $h=0$, so the zero-profit half-spread $h^*$ is unique. With $c\nu=0$ and $\rho=\lambda_U/\lambda_I$, $h^*=\sigma\sqrt L\,z^*(\rho)$, where $\rho z^*=2\psi(z^*)$ and $z^*(1)=0.4363$.

This is the zero-profit condition of \citet{GlostenMilgrom1985} and \citet{CopelandGalai1983} with a Gaussian value innovation, adapted from the stale-quote sniping setting of \citet{BudishCramtonShim2015}. We use it only to state that, for given $\rho$, the competitive half-spread is proportional to $\sigma\sqrt L$, and that under Proposition~\ref{prop:builder} it equals the update and inventory cost per fill. For ETH volatility, $h^*\approx0.11$, $0.31$ and $1.7$\,bps at $L=0.05$, $0.4$ and $12$\,s when $\rho=1$, and $0.04$--$0.22$, $0.12$--$0.61$ and $0.6$--$3.3$\,bps over $\rho\in[1/4,4]$. Since $\rho$ is not observed, these values only illustrate the $\sigma\sqrt L$ scaling; the $12$\,s value describes a PropAMM whose updates go through the public mempool, not the builder-side regime of Proposition~\ref{prop:builder}.

The comparison with inventory-based quoting is direct. In \citet[Section~3.2, eqs.~(29)-(30)]{AvellanedaStoikov2008}, a maker with risk aversion $\gamma_{\rm AS}$, inventory $q$, horizon $T_{\rm AS}$ and order arrivals of intensity $Ae^{-k_{\rm AS}\delta}$ quotes, to first order, around the reservation price $X_t-q\gamma_{\rm AS}\sigma^2(T_{\rm AS}-t)$ with total spread $\gamma_{\rm AS}\sigma^2(T_{\rm AS}-t)+\tfrac{2}{\gamma_{\rm AS}}\ln(1+\gamma_{\rm AS}/k_{\rm AS})$. That spread contains no adverse-selection term, while $h^*$ above contains no inventory term; their spread scales with $\sigma^2$ times the horizon, ours with $\sigma\sqrt L$. A model that combines both is outside the scope of this paper.

\section{Where the results break}\label{sec:break}

Several remarks are in order:
\begin{enumerate}
\item \emph{Exact fair value.} Assumption~\ref{A:exact} centres the quote at fair value. With independent Gaussian estimation error, the charge is bounded away from zero as $L\to0$ (Remark~\ref{rem:eta}). 

In practice the mid need not sit at fair value. A maker holding excess inventory of one token skews its quote to rebalance: it keeps the bid at its usual level and lowers the ask, so that the excess token sells faster. While the imbalance lasts, the quote is asymmetric and its mid lies below fair value by half the skew.

If the ask is lowered by $\delta\ge0$ while the bid is unchanged, Lemma~\ref{lem:psi} applied side by side gives $\sigma\sqrt{L}\,[\psi(h/\sigma\sqrt{L})+\psi((h-\delta)/\sigma\sqrt{L})]$. In \citet[eq.~(29)]{AvellanedaStoikov2008} the skew shifts both quotes, by $\delta=q\gamma_{\rm AS}\sigma^2(T_{\rm AS}-t)$. The same computation then gives $\sigma\sqrt L\,[\psi((h-\delta)/\sigma\sqrt L)+\psi((h+\delta)/\sigma\sqrt L)]$, with the same limit $(\delta-h)^+$ as $L\to0$. As $L\to0$ this vanishes if $\delta<h$ and tends to $\delta-h$ if $\delta>h$, the price of rebalancing rather than adverse selection.

\item \emph{Arrival time.} If the informed taker's arrival time is uniform over the window, the loss is $\bar\AS$ of Corollary~\ref{cor:unif} rather than $\AS(L,h)$; at $h=0$ it is two thirds of $\AS(L,h)$. Arbitrageurs who monitor continuously \citep{BudishCramtonShim2015} pick off the quote at the first time $|X-X_s|>h$, which corresponds to neither case.
\item \emph{Log price versus price.} $X$ is a log price, whereas $V'=x$ is a statement in price units. Using them together is a linearisation with relative error of order $10^{-4}$ times the swap in bps.
\item \emph{Arithmetic Brownian motion.} Under geometric Brownian motion the log price has drift $\alpha-\sigma^2/2$. At 12\,s and $|\alpha|\le1$ per year, its effect is below $5\times10^{-3}$\,bps, about $0.12\%$ of the diffusive scale of $3.9$\,bps. Jumps would change the CFMM's constant $\beta$ and the Gaussian forms involving $\psi$, but not Proposition~\ref{prop:dist}, which requires only continuous paths.
\item \emph{Risk neutrality.} Assumption~\ref{A:val} makes inventory costless in expectation, whereas risk aversion or hedging costs would introduce a per-fill inventory cost. In the decomposition of Proposition~\ref{prop:pnl}, LVR sits in the spread term and inventory in the market-risk term, which has zero mean; an inventory cost would enter as a separate hedging-cost term or as a penalty on the variance of the market-risk term. 

In expectation the two do not overlap: since the market-risk term has mean zero whatever the inventory, the whole expected LVR sits in the spread term, and any expected inventory cost must come from a separate term. The same holds for a penalty on variance under Assumptions~\ref{A:bm}-\ref{A:inf}, for any inventory $q_s$ carried into the window $[s,u]$. With $D=X_u-X_s$, the spread term of the window is $S(D)=-(|D|-h)^+$, and its covariance with each part of the market-risk term vanishes. More precisely,
\begin{itemize}
\item[(i)] Market-risk increments before $s$ are $\F_s$-measurable and $D$ is independent of $\F_s$, so their covariance with $S$ is zero. 
\item[(ii)] The increment within the window is $q_sD$, and $\E[S(D)D]=0$ because $S$ is even and $D$ is symmetric. \item[(iii)] Increments after $u$ have zero mean given $\F_u$, and $S$ is $\F_u$-measurable. Hence the variance of the P\&L has no cross term between LVR and inventory. The argument relies on the symmetry of the quote around $X_s$ and of the informed flow. 
\end{itemize}

A model in which the maker skews its quotes with inventory violates (ii) and moves part of the inventory cost into the spread term, as in the first remark.

\item \emph{Constant volatility.} With stochastic $\sigma_t$, the expected local time depends on the integrated variance over the window. Volatility estimated from 5-minute returns may misstate sub-second variance, and $\AS$ inherits that error through $a=\sigma\sqrt L$.
\item \emph{Builder-side ordering.} Proposition~\ref{prop:builder} gives sufficient conditions, namely (B1), (B2) and the martingale hypothesis. The timing rule implies (B1) only when latencies are equal and submission time equals information time. Condition (B2) is an assumption about the builder's conduct, not a protocol guarantee, and the martingale hypothesis fails for takers with information outside the price filtration (condition (B3)). Moreover, maker priority applies only within blocks built by participating builders \citep{NeuderBahrani2026TodayTomorrow}.
\item \emph{CFMM fee split.} Equation~\eqref{eq:split} is first order in $g$ and assumes $\xi\ll1$, and it does not model gas or priority competition among arbitrageurs.
\end{enumerate}

\section{Conclusion}\label{sec:concl}
Following \citet{RiskTungWang2026}, the LVR of a CFMM and that of a replenished quote can both be written as half the local time of the price integrated against the depth measure, and we state this representation for measures with atoms. For a CFMM it gives the pool's loss path by path. 

For an actual PropAMM quote, which is taken once, it equals the loss only in expectation, and that expectation is the known value of a stale quote, a Bachelier strangle that can be computed without local time. 

The representation is nevertheless useful for the comparison. The CFMM's depth is a fixed density, which produces MMRZ's rate of $\sigma^2/8$ per unit of value and time for the constant-product pool, and block length changes only who receives it. A PropAMM's depth is a pair of atoms that the maker re-centres at every update. This turns LVR into a charge per window, $2\sigma\sqrt L\,\psi(h/\sigma\sqrt L)$ per informed arrival at the end of the window, which a shorter lag reduces rather than redistributes.

For a Brownian price and a compactly supported holding density, a dense ladder that is never re-centred provides a case in which the two coincide. Gross LVR is zero if the taker's side and the execution event are measurable at the maker's last update and the price is a martingale in a filtration containing the taker's information; we establish these only as sufficient conditions.

Some questions remain open. First, the fee split for CFMMs relies on a renewal law of large numbers for the overshoots and on the order of the probability of reaching the far edge of the band, which we do not prove here (Appendix~\ref{app:cpmm}, Step C4). Also, a model that combines inventory risk and adverse selection in the quoting rule is outside the scope of this paper; an inventory skew already moves part of the inventory cost into the spread term (Section~\ref{sec:break}). Finally, under stochastic volatility the sign of the bias of a constant-$\sigma$ calibration depends on $h/a$ and on the law of $a$ (Remark~\ref{rem:convex}), and it would be interesting to determine it for the volatility models used in practice.


\section*{Statements and Declarations}

\paragraph{Competing interests.} The authors are affiliated with Pol Labs. Pol Labs develops PropAMMs with Aligned and collaborates with Titan Builder, an Ethereum block builder. This statement is provided as a disclosure; under Springer's competing interests policy, the authors declare that they have no competing interests.

\paragraph{Funding.} No funding was received for conducting this study.

\paragraph{Data availability.} Data can be accessed on-chain.

\paragraph{Author contributions.} SDP, AMG, JPP: conceptualization, methodology, formal analysis, data analysis, writing -- original draft, writing -- review and editing.  During the preparation of this work the authors used Claude Opus 5.5 and Fable 5 (Anthropic) to write and debug the Python scripts, to check proofs and computations, and to edit the grammar and orthography of the manuscript. The authors take full responsibility for the content of this publication.

\appendix
\sloppy
\section{Proofs}\label{app:proofs}

\paragraph{Lemma~\ref{lem:psi}.} Write $D=aZ$ with $Z\sim N(0,1)$. Then $\E[(aZ-h)^+]=\int_{h/a}^\infty(az-h)\varphi(z)\,dz$. 

Since $\varphi'(z)=-z\varphi(z)$, $\int_z^\infty y\varphi(y)\,dy=\varphi(z)$,   the integral is $a\varphi(h/a)-h\Phibar(h/a)=a\psi(h/a)$. Now,

\begin{itemize}
\item[(i)] $\psi'(z)=\varphi'(z)-\Phibar(z)+z\varphi(z)=-z\varphi(z)-\Phibar(z)+z\varphi(z)=-\Phibar(z)$; then $\psi''=\varphi$.

\item[(ii)] $\psi(0)=\varphi(0)$.

\item[(iii)] The Mills-ratio expansion $\Phibar(z)=\varphi(z)(z^{-1}-z^{-3}+O(z^{-5}))$ gives $\psi(z)=\varphi(z)(1-1+z^{-2}+O(z^{-4}))$.

\item[(iv)] Both sides tend to $0$ as $z\to\infty$ and have derivative $-\Phibar(z)$.

\item[(v)] $\frac{d}{da}[a\psi(h/a)]=\psi(z)+a\psi'(z)(-h/a^2)=\psi(z)+z\Phibar(z)=\varphi(z)$, $z=h/a$.
\end{itemize}

\paragraph{Corollary~\ref{cor:unif}.} \,

\emph{Step 1.} The arrival time is independent of $W$. So, the expected loss is $\frac1L\int_0^L\AS(t,h)\,dt$. 

\emph{Step 2.} For $h>0$, substitute
 $t=h^2/(\sigma^2y^2)$, so $dt=-2h^2\sigma^{-2}y^{-3}dy$ and $\sigma\sqrt t=h/y$:
\[
\int_0^L\sigma\sqrt t\,\psi\Bigl(\frac{h}{\sigma\sqrt t}\Bigr)dt=\frac{2h^3}{\sigma^2}\int_z^\infty\psi(y)\,y^{-4}\,dy,\qquad z=\frac{h}{\sigma\sqrt L}.
\]

\emph{Step 3.} Integrate by parts with Lemma~\ref{lem:psi}(i): $$\int_z^\infty\psi y^{-4}dy=\frac{\psi(z)}{3z^3}-\frac13\int_z^\infty\Phibar(y)y^{-3}dy.$$

\emph{Step 4.} $J(y)=-\frac{\Phibar(y)}{2y^2}+\frac{\varphi(y)}{2y}-\frac{\Phibar(y)}{2}$ satisfies $J'(y)=\Phibar(y)/y^3$ (direct differentiation, using $\varphi'=-y\varphi$) and $J(\infty)=0$, so $\int_z^\infty\Phibar(y) y^{-3}dy=\frac{\Phibar(z)}{2z^2}-\frac{\varphi(z)}{2z}+\frac{\Phibar(z)}{2}$. 

\emph{Step 5.} With $h^3/\sigma^2=z^3\sigma L^{3/2}$,
\[
\int_0^L\sigma\sqrt t\,\psi\,dt=\sigma L^{3/2}\Bigl[\tfrac23\psi(z)-\tfrac13\bigl(z\Phibar(z)-z^2\varphi(z)+z^3\Phibar(z)\bigr)\Bigr]=\tfrac13\sigma L^{3/2}M(z),
\]
using $\psi=\varphi-z\Phibar$, and multiplying by $2/L$ gives \eqref{eq:unif}. As a check at $h=0$, 
$$\frac1L\int_0^L2\sigma\sqrt t\,\varphi(0)\,dt=\frac43\sigma\sqrt L\varphi(0)=\frac23\sigma\sqrt L\,M(0),$$ since $M(0)=2\varphi(0)$.

\section{CFMM with fees and discrete blocks}\label{app:cpmm}
This appendix derives \eqref{eq:split} and Proposition~\ref{prop:vol}(b) for completeness. The closed form of the split is \citet[Corollary~3.1]{NezlobinTassy2025}, and the analogue for Poisson block times is in \citet{MilionisMoallemiRoughgarden2025Fees}.

We need the following assumptions.

\begin{itemize}
\item[(F1)] A fee $\gamma$ is charged on the input and retained in reserves; $g=-\log(1-\gamma)$. 
\item[(F2)] At the end of each block an arbitrageur trades until the fee-inclusive marginal price equals $P$; there is no gas and no other flow. \item[(F3)] Log returns per block are i.i.d.\ $N(0,s^2)$, with $s=\sigma\sqrt\Delta$. 
\item[(F4)] All statements are to first order in $g$ and in the overshoot. 
\end{itemize}

Notation: $p$ is the pool's marginal price, $\chi=\log(P/p)$ the mispricing, $d_i\ge0$ the overshoot of arbitrage $i$, $r_t$ the log return of block $t$, $\pi_t$ the change in $\log p$ caused by the arbitrage in block $t$, and $\mathrm{QV}=\sum_tr_t^2$ the quadratic variation.

\emph{Step C1 (band).} Buying from the pool costs $p/(1-\gamma)$ at the margin, and selling to it pays $p(1-\gamma)$. The arbitrageur therefore trades if and only if $|\chi|>g$ and leaves $\chi=\pm g$.

\emph{Step C2 (identity).} With $\chi_{t+1}=\chi_t+r_t-\pi_t$ and, on a trade, $\chi_t+r_t=\pm(g+d)$, $\pi_t=\pm d$: $\chi_{t+1}^2=(\chi_t+r_t)^2-(2gd+d^2)$. Summing, $\mathrm{QV}=\sum_i(2gd_i+d_i^2)+(\chi_T^2-\chi_0^2)-2\sum_t\chi_tr_t$. The second term is bounded by $g^2$; the third is a martingale of order $g\sqrt{\mathrm{QV}}$.

\emph{Step C3 (per trade, first order).} We use two approximations, each of first order in $g$ and in $d$: the pool value $V$ is treated as constant across one arbitrage, and the external price $P$ is replaced by the pool price $p$ wherever they multiply small quantities ($P/p=e^{\pm(g+d)}=1+O(g+d)$). The constant-product pool has $x\propto p^{-1/2}$, so the value of $X$ moved per unit of $\log p$ is $xP/2\approx V/4$. An arbitrage that pushes $\log p$ by $d$ moves volume $Vd/4$ and buys at effective prices $Pe^{u-d}$, $u\in[0,d]$, so its profit is $\int_0^d(V/4)(d-u)\,du=Vd^2/8$ and the fee is $g\,Vd/4$. Summing over the $N$ trades and using C2, $\mathrm{fees}+\mathrm{arbitrage}=V\,\mathrm{QV}/8+O(Vg^2)+O(Vg\sqrt{\mathrm{QV}})$, and the remainders are $o(\mathrm{QV})$ only as the number of blocks $N\to\infty$. Then $\mathrm{QV}/8\to\sigma^2T/8$ per unit of value.

\emph{Step C4 (ratio and overshoot law).} The arbitrage share is $\sum_id_i^2/(\sum_id_i^2+2g\sum_id_i)$. Replacing the ratio of path sums by $\kappa/(1+\kappa)$ with $\kappa=\E[d^2]/(2g\E[d])$ requires a renewal law of large numbers for the overshoots between arbitrages, which we do not prove here; we therefore regard this step as a first-order heuristic. The arbitrage profit per unit of volume is $(Vd^2/8)/(Vd/4)=d/2$, that is, $\E[d^2]/(2\E[d])$ across trades. For $g=0$, $d=|r|$ and $\E[r^2]/(2\E|r|)=s^2/(2s\sqrt{2/\pi})=s\sqrt{\pi/8}$. For $\xi=s/g\ll1$, the far edge of the band is reached with a probability that vanishes with $\xi$; we expect this probability to be of order $\xi$ per arbitrage episode but do not prove it. The overshoots are then the ladder heights of a Gaussian random walk over one barrier, for which the cited results give $\E[H^2]/(2\E[H])=\beta s$ with $\beta=-\zeta(1/2)/\sqrt{2\pi}$ \citep{BroadieGlassermanKou1997,AsmussenGlynnPitman1995}. Hence $\kappa=\beta s/g$.

\bibliographystyle{apacite}
\bibliography{refs}

\end{document}